\documentclass[10pt,twocolumn,letterpaper]{article}

\usepackage[pagenumbers]{cvpr} 

\usepackage{flushend}

\definecolor{cvprblue}{rgb}{0.21,0.49,0.74}
\usepackage[pagebackref,breaklinks,colorlinks,allcolors=cvprblue]{hyperref}

\def\confName{CVPR}
\def\confYear{2027}

\title{
Frozen LLMs Meet Radio: Unifying Signal Cognition and Wireless Sensing
}

\author{
Wenhui Li, Zheyu Liu, Jiazhen Lei, Yuxin Sha, and Xiaohua Tian\\
Shanghai Jiao Tong University, Shanghai 200240, China\\
{\tt\small lwh1999@sjtu.edu.cn, lzy040616@sjtu.edu.cn, leijz@sjtu.edu.cn,}\\
{\tt\small cindysha@sjtu.edu.cn, xtian@sjtu.edu.cn}
}

\begin{document}
\maketitle
\begin{abstract}
Integrating the Radio Frequency (RF) modality into Large Language Models (LLMs) is promising for unified electromagnetic awareness, but existing methods largely adapt RF to vision or task-specific labels: 
many magnitude-spectrogram pipelines can discard phase and spatiotemporal continuity, full fine-tuning is costly and can risk distorting the pretrained semantic space, and task heads can underuse the LLM's reasoning and cross-task generalization. 
We ask whether RF understanding can instead be achieved with a frozen LLM, and hypothesize that the bottleneck lies more in the input-side physical-semantic interface than in LLM parameter capacity. 
We propose a lightweight RF interface that maps raw complex-valued in-phase/quadrature (I/Q) data into a frozen LLM's semantic space. 
It consists of a complex-valued convolutional neural network (CNN) tokenizer that preserves I/Q phase and local temporal structure to produce discriminative, physically faithful, prompt-agnostic RF tokens; 
a prompt-conditioned dual-attention mapper that aligns RF tokens with language semantics by routing attention over the shared token sequence; 
and an evidence-slot supervision scheme that grounds RF tokens in shared physical attributes and lets each prompt select only the evidence it requests. 
The same interface unifies signal cognition and wireless sensing without LLM fine-tuning or task-specific heads. 
Experiments on public benchmarks show that this frozen-LLM interface matches or exceeds prior vision-based RF-LLM baselines in signal cognition, establishes a unified raw-I/Q evaluation for wireless sensing not directly addressed by prior baselines, improves generalization to unseen signal conditions, and reduces adaptation and inference cost.
\end{abstract}

    
\section{Introduction}
\label{sec:intro}

Radio frequency (RF) signals are a pervasive physical modality: 
they carry communication bits, support detection and localization, and encode rich sensing information from the environment \cite{BeamFi_imwut25, uCeiverFi_mobicom25, CloakFi_infocom26}. 
Recent multimodal large language models (MLLMs) offer a promising route to unify these capabilities by mapping non-textual signals into a shared semantic space \cite{achiam2023gpt,alayrac2022flamingo,chen2024vall}. 
However, extending this paradigm to RF is non-trivial: RF data are complex-valued, high-volume, and tightly coupled with physical propagation, making naive modality adaptation insufficient.

Existing RF-LLMs largely follow vision-centric or task-specific adaptation routes.
i) Many convert I/Q data into magnitude spectrograms and reuse visual encoders \cite{RFGPT_arXiv2602,RFAnalyzer_arXiv2605}.
This can discard phase and spatiotemporal continuity, and impose visual priors ill-suited to complex-valued signals.
ii) Others fine-tune the LLM on RF tasks \cite{RFGPT_arXiv2602,MERLIN_cvpr26}.
This is costly and can risk distorting the pretrained semantic space and causing catastrophic forgetting.
iii) Still others attach task-specific heads and treat the LLM as a feature extractor \cite{SpectrumFM_jsac26, EMind_arXiv2508, Wave2Body_arXiv2607}.
This can underuse its in-context reasoning and cross-task generalization.
These recipes have advanced RF-LLMs but largely adapt RF to visual or label spaces, leaving the RF-to-semantics interface under-explored.

\begin{figure}[t]
  \centering
   \includegraphics[width=0.95\linewidth]{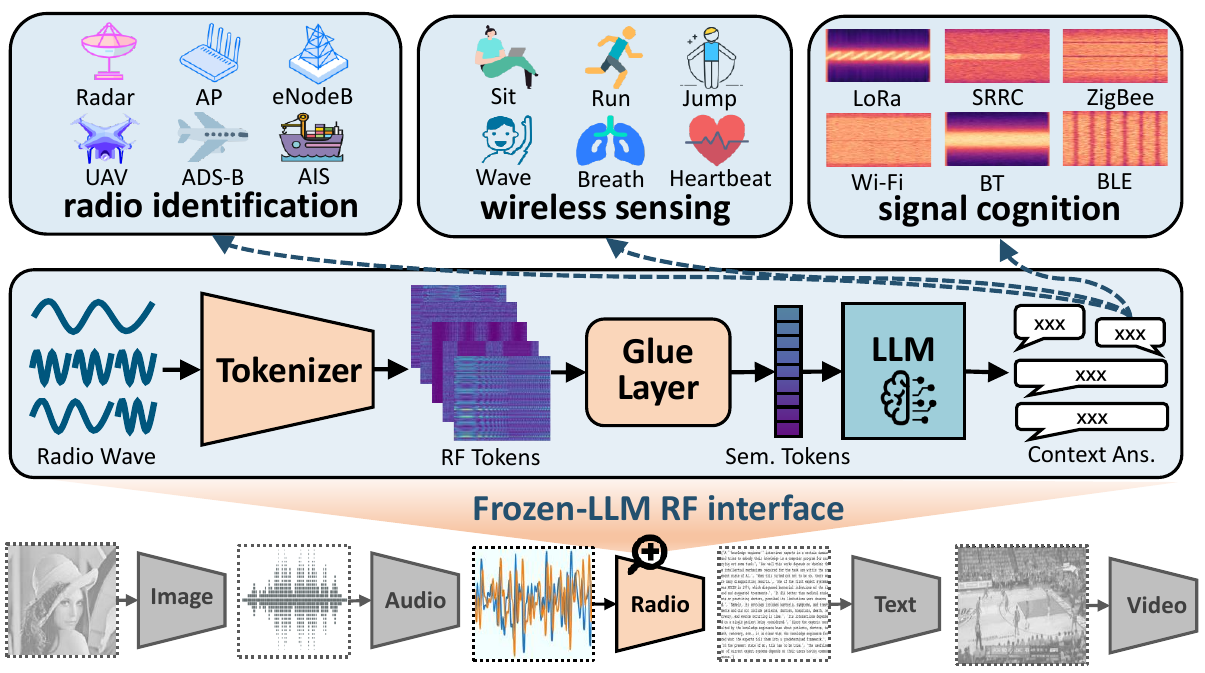}
   \caption{Raw complex-valued I/Q is tokenized by a complex-valued CNN tokenizer, routed by a prompt-conditioned mapper into a frozen LLM, and decoded into signal-cognition or sensing answers without LLM fine-tuning or task-specific heads.}
   \label{fig:teaser}
\end{figure}

\vspace{-0.5\baselineskip}

Our key hypothesis is that the bottleneck of RF-LLMs lies more in the input-side physical-semantic interface than in LLM parameter capacity.
A frozen LLM provides a fixed language-semantic anchor and preserves in-context reasoning, avoiding task-head collapse and full fine-tuning cost; this mirrors the frozen-LLM + connector recipe in vision-language models, where keeping the backbone frozen avoids catastrophic forgetting \cite{liu2023visual, zhang2026oplora}.
If RF tokens are physically faithful and semantically grounded, a lightweight interface can suffice.
Crucially, the RF tokenizer should produce a single prompt-agnostic token sequence; the interface learns to route the same tokens to prompt-relevant physical evidence.
We therefore propose a frozen-LLM RF interface that maps raw complex-valued I/Q data into the semantic space through a lightweight encoder-mapper pipeline, unifying signal cognition and wireless sensing within one interface.
This is not merely an application goal: it imposes a technical constraint that both task families share a unified raw baseband I/Q representation, rather than task-specific spectrograms or Channel State Information (CSI) pipelines.

Realizing this interface entails three coupled challenges: discriminative yet physically faithful RF tokenization, prompt-conditioned projection under a fixed token budget, and semantic supervision for unified cognition and sensing. 
We address them with a complex-valued CNN tokenizer, a prompt-conditioned dual-attention mapper, and an evidence-slot supervision scheme, respectively; Section \ref{sec:motiv} details each challenge.


Our contributions are as follows.
\begin{itemize}
    \item \textbf{Problem and paradigm.}
    We identify and empirically validate the input-side physical-semantic interface as a key bottleneck of RF-LLMs, and propose a frozen-LLM RF understanding paradigm that unifies signal cognition and wireless sensing without LLM fine-tuning or task-specific heads.
    \item \textbf{Method.}
    We introduce a lightweight RF interface coupling:
    i) complex-valued CNN tokenization for discriminative and physically faithful prompt-agnostic RF representations,
    ii) a prompt-conditioned cross-/self-attention mapper that modulates queries and biases attention over a single RF token sequence to route prompt-relevant evidence,
    and iii) evidence-slot supervision with prompt-conditioned rendering and counterfactual prompt training, which grounds RF tokens in shared physical attributes and improves cross-task generalization.
    \item \textbf{Empirical validation.}
    On public benchmarks, the frozen-LLM interface outperforms vision-based RF-LLM baselines on signal-cognition benchmarks and remains competitive with a fully fine-tuned RF-LLM on several strategy-reasoning subtasks. It also establishes a unified raw-I/Q evaluation for wireless sensing not directly addressed by prior RF-LLM baselines, and improves generalization and adaptation efficiency. We further provide ablations and an explicit analysis of trade-offs against fully fine-tuned RF-LLMs.
\end{itemize}

\section{Related Work}
\label{sec:related}

\textbf{RF-LLMs and RF foundation models.}
Recent work has integrated LLMs into the wireless domain. 
One line treats Transformer backbones as large-capacity feature extractors: 
EMind \cite{EMind_arXiv2508} and SpectrumFM \cite{SpectrumFM_jsac26} tokenize I/Q waveforms or perform self-supervised pre-training for downstream tasks such as positioning, channel estimation, and RF identification. 
Another line leverages LLMs within operational toolchains, using 3GPP fine-tuning, RAG, or agent pipelines for network operations \cite{TelecomLLM_globecom23}, protocol understanding \cite{wirelessLLM_arXiv2405}, decision-making \cite{WirelessBench_arXiv2603, SpectrumLLM_wc25}, and simulation code generation \cite{RadioMaster_arXiv2606}. 
These systems demonstrate the value of LLMs in wireless workflows, but they either fine-tune the backbone or operate on abstracted textual inputs, and thus do not provide a unified physical-semantic interface for raw RF waveforms.

\textbf{Semantic RF representation and sensing.}
A growing body of work maps RF data into semantic spaces. 
RadioLLM \cite{RadioLLM_arXiv2501} adopts a Q-Former to extract I/Q semantic for cognitive radio; we include a Q-Former-style mapper as an ablation Tab. \ref{tab:ablation}.
Wave2Body \cite{Wave2Body_arXiv2607} and ADL-CLIP \cite{ADLCLIP_mobisys26} align motion semantics with physical waveforms for sensing; 
RF-GPT \cite{RFGPT_arXiv2602} and RF-Analyzer \cite{RFAnalyzer_arXiv2605} convert RF data into image-modality tokens; and MERLIN \cite{MERLIN_cvpr26} uses an encoder-projector to map RF signals into a semantic space for benchmark training. 
These approaches establish important groundwork, yet they largely rely on visual conversion, task-specific supervision, or LLM adaptation. 
In contrast, we keep the LLM frozen and learn a lightweight interface directly from raw complex-valued I/Q, targeting both signal cognition and wireless sensing.

\begin{figure*}
  \centering
  \begin{subfigure}{0.24\linewidth}
    \includegraphics[width=0.97\linewidth]{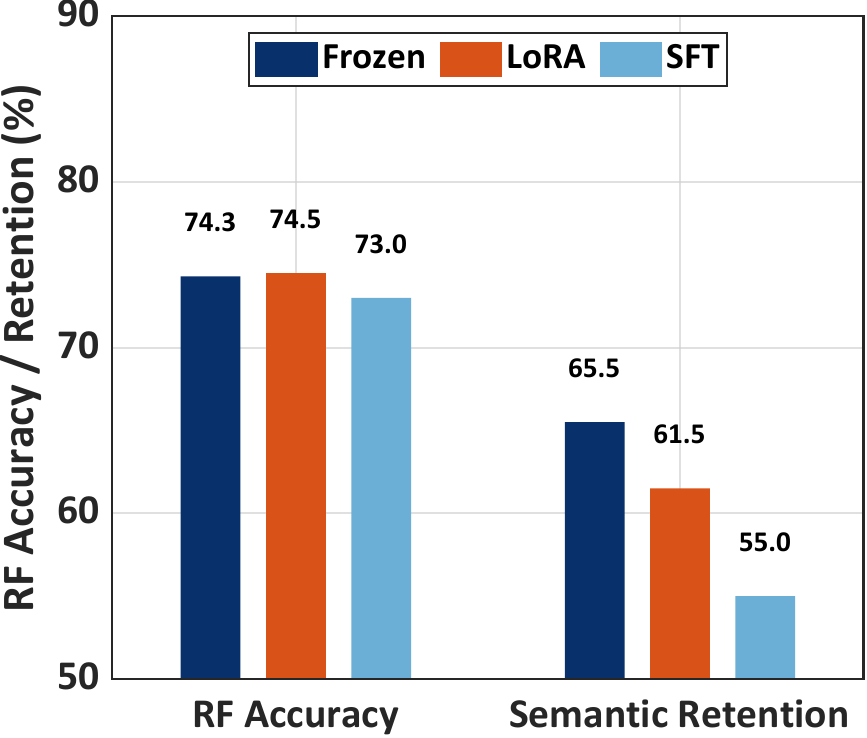}
    \caption{Frozen vs.\ LoRA.}
    \label{fig:motivation_1}
  \end{subfigure}
  \hfill
  \begin{subfigure}{0.24\linewidth}
    \includegraphics[width=0.97\linewidth]{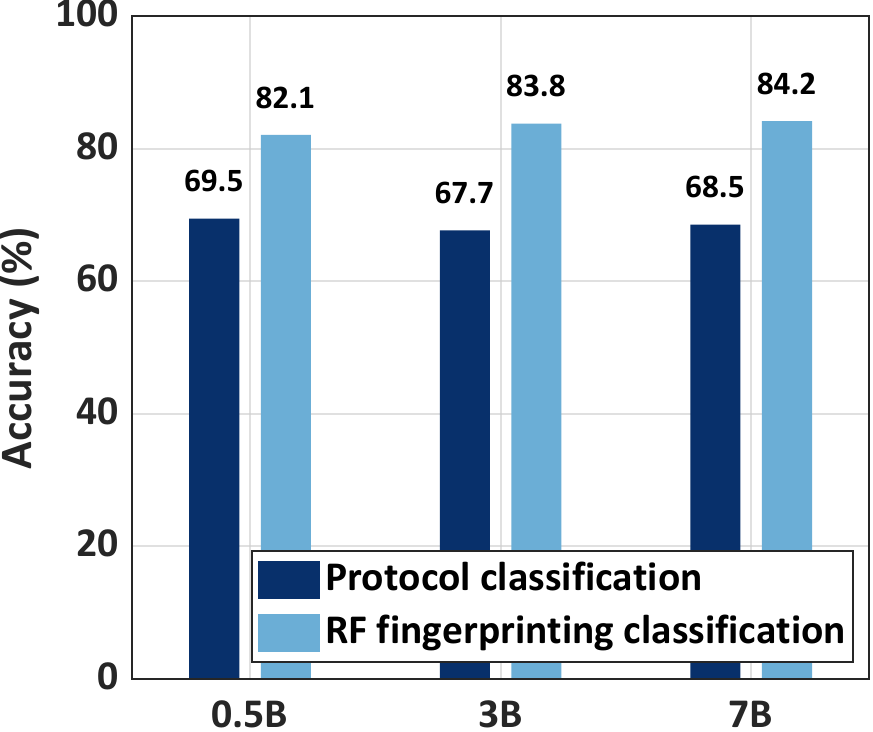}
    \caption{LLM scale.}
    \label{fig:motivation_2}
  \end{subfigure}
  \hfill
  \begin{subfigure}{0.24\linewidth}
    \includegraphics[width=0.97\linewidth]{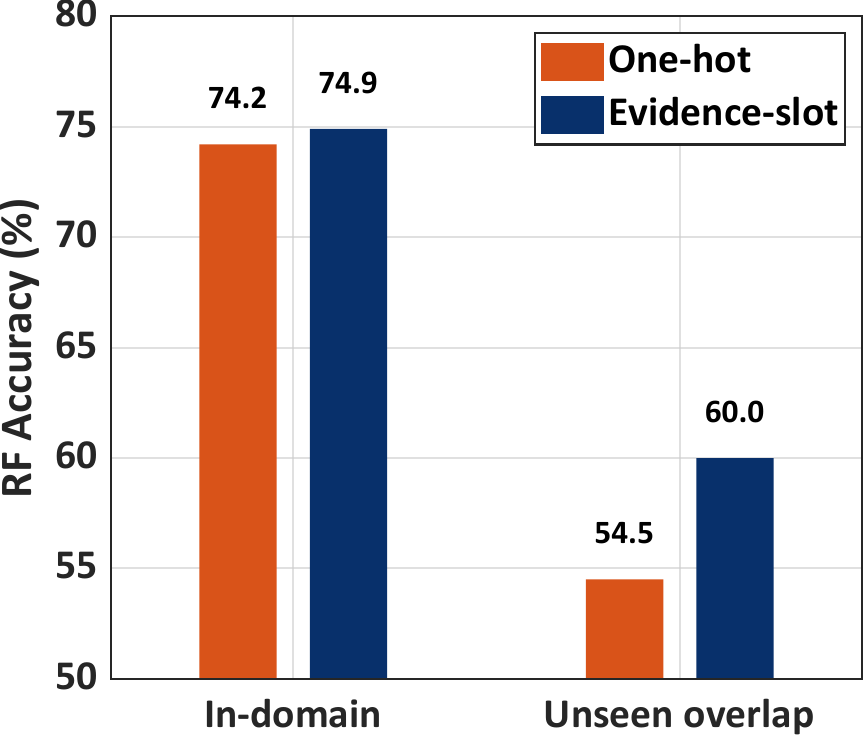}
    \caption{One-hot vs.\ evidence slots.}
    \label{fig:motivation_3}
  \end{subfigure}
  \hfill
  \begin{subfigure}{0.24\linewidth}
    \includegraphics[width=0.97\linewidth]{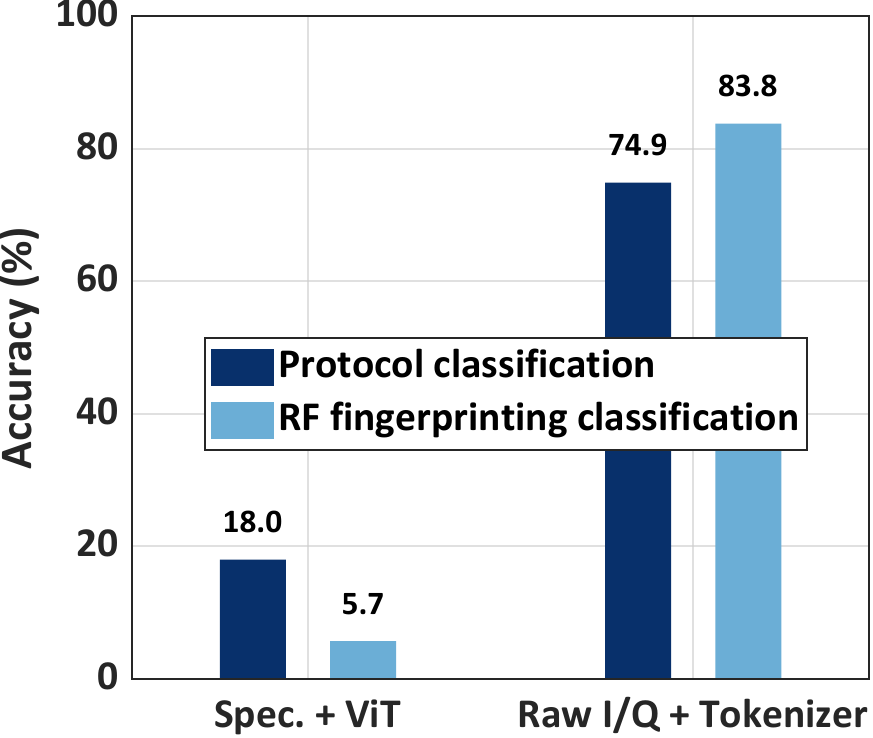}
    \caption{Spectrogram vs.\ raw I/Q.}
    \label{fig:motivation_4}
  \end{subfigure}
  \caption{Diagnostic analysis motivating the frozen-LLM RF interface.
  (a) Frozen vs.\ SFT vs.\ LoRA on Qwen2.5-3B: protocol classification accuracy and MMLU (500-sample subset); LoRA uses rank 8, $\alpha{=}16$. Comparable RF accuracy, far fewer trainable parameters, better general semantics.
  (b) Qwen2.5 0.5B/3B/7B with the same interface and data: RF accuracy remains nearly flat on both protocol classification and RF fingerprinting.
  (c) One-hot vs.\ evidence-slot supervision: comparable in-domain accuracy, but a clear margin on unseen overlap.
  (d) Magnitude spectrogram with a fine-tuned ViT (Qwen2.5-3B-VL, SFT) vs.\ raw complex I/Q with the frozen LLM: the spectrogram route underperforms on phase-sensitive sensing.}
  \label{fig:motivation}
\end{figure*}

\textbf{Multimodal interfaces and parameter-efficient adaptation.}
The canonical MLLM recipe connects a modality encoder to a frozen or partially tuned LLM through a projection layer \cite{girdhar2023imagebind}, as in LLaVA-style \cite{liu2023visual} training and BLIP-2's Q-Former \cite{li2023blip2}. 
When the LLM is kept frozen, as in LLaVA Stage-1 and BLIP-2, general semantics are preserved by construction; once the backbone is updated, forgetting reappears, which is why parameter-efficient methods such as LoRA \cite{hu2022lora} reduce but do not eliminate this risk.
However, these designs are developed mainly for vision, audio, or language, and assume dense, real-valued, well-normalized inputs \cite{achiam2023gpt,alayrac2022flamingo,chen2024vall}. 
RF signals are complex-valued, phase-sensitive, high-volume, and heterogeneous across tasks, so a direct transfer of visual interfaces is insufficient. 
{Our work asks what such a frozen-LLM interface must preserve when the input is raw complex-valued I/Q rather than dense real-valued pixels or audio.


\textbf{Positioning.} 
Unlike prior RF-LLMs that adapt RF to vision, fine-tune the LLM, or attach task heads, we identify the input-side physical-semantic interface as the key bottleneck and show that a frozen LLM with tokenization, attention-based mapping, and semantic-expanded supervision can unify signal cognition and wireless sensing.




\section{Motivation}
\label{sec:motiv}


\subsection{Problem Formulation}
\label{sec:problem}

We consider raw complex-valued I/Q baseband sequences \(x \in \mathbb{C}^{L}\)
(equivalently \(x \in \mathbb{R}^{L \times 2}\)) captured by radio front ends.
Let \(\Phi\) denote a pretrained LLM whose parameters are \emph{fully frozen}.
We freeze \(\Phi\) and train a lightweight complex-valued tokenizer \(f_{enc}\) and a glue layer mapper \(g_{\theta}\).
The tokenizer produces a prompt-agnostic RF token sequence
\begin{equation}
    R = f_{enc}(x),
\end{equation}
and the mapper maps it, conditioned on a task instruction \(q\), into the LLM's semantic token space:
\begin{equation}
    z = g_{\theta}(R,q).
\end{equation}
The same \(R\) is reused for all instructions; only \(g_{\theta}\) conditions on \(q\).
The frozen LLM then performs conditional inference \(p(y \mid z,q)\).
The interface supports both \emph{signal cognition} (detection, protocol recognition, interference reasoning) and \emph{wireless sensing} (activity recognition, RF fingerprinting).
We focus on the understanding direction; generation and synthesis are left for future work.


\subsection{Diagnostic Analysis}
\label{sec:diagnostic}

Before introducing the design of RF interface, we ask: \emph{where does the bottleneck of RF-LLMs actually lie?}
We conduct controlled diagnostic experiments with the same LLM backbone and RF data, and summarize the observations in Fig. \ref{fig:motivation}. 
All diagnostics use the design described in Section \ref{sec:method} with only one factor varied; full experimental settings are deferred to Section \ref{sec:exper}.

\paragraph{O1: Freezing is viable and preserves general semantics.}
On Qwen2.5-3B with the same data and proposed structure, we compare a frozen LLM with a trainable interface against SFT and LoRA (rank 8, $\alpha{=}16$, applied to all linear layers).
Both SFT and LoRA attain competitive RF accuracy (radio protocol classification), but they update the LLM and measurably degrade general instruction following Measuring Massive Multitask Language Understanding (MMLU, 5-shot, 500-sample subset) \cite{Hendrycks2020MeasuringMM}; 
the frozen interface attains comparable RF accuracy with far fewer trainable parameters and better preserves general semantics (Fig. \ref{fig:motivation_1}).
This suggests that the LLM itself need not be adapted; instead, the burden shifts to the input-side interface.

\vspace{-0.5\baselineskip}
\paragraph{O2: RF accuracy is largely insensitive to LLM scale.}
Holding the interface and data fixed, we vary the frozen Qwen2.5 backbone from 0.5B to 3B and 7B and report RF accuracy on the same signal-cognition benchmark.
RF accuracy remains nearly flat across scales (Fig. \ref{fig:motivation_2}).
If RF understanding were limited by LLM capacity, larger backbones should help substantially; under our controlled setting, the marginal gain from 0.5B to 7B suggests that the bottleneck lies in how RF information is presented to the LLM rather than in the LLM's parameter capacity.

\vspace{-0.5\baselineskip}
\paragraph{O3: Hard labels encourage classifier-like memorization.}
We compare one-hot supervision with evidence-slot supervision under the same frozen LLM and tokenizer.
In-domain accuracy is similar, but with one-hot labels the interface underperforms on unseen overlap, i.e., test signals whose overlap conditions are absent from training, whereas shared evidence slots retain a clear margin (Fig. \ref{fig:motivation_3}).
Hard labels encourage label memorization, whereas evidence-slot supervision forces the glue layer to route prompt-relevant physical evidence and generalize better to unseen signal conditions.


\vspace{-0.5\baselineskip}
\paragraph{O4: Magnitude-spectrogram inputs lose physical fidelity.}
We compare a vision-centric SFT pipeline (Qwen2.5-3B-VL fine-tuned on magnitude spectrograms with its ViT encoder) against our raw complex I/Q path under the frozen LLM, using the same data and evaluation protocol.
On phase-sensitive sensing tasks such as RF fingerprinting, the spectrogram route loses phase and spatiotemporal continuity and underperforms in our controlled comparison, whereas the complex encoder preserves amplitude-phase structure (Fig. \ref{fig:motivation_4}).
Notably, the spectrogram route is fully fine-tuned, so its gap to the frozen raw-I/Q path indicates that physical fidelity matters more than adaptation mode.
This motivates tokenizing directly from raw I/Q rather than converting RF to vision.

\paragraph{From observations to design principles.}
O1 and O2 indicate that the bottleneck is the input-side interface rather than LLM capacity, and that freezing shifts the burden to a strong mapper. 
O4 requires physical fidelity, while O3 requires semantic rather than categorical supervision. 
These yield three principles: 
i) tokenize raw I/Q faithfully and efficiently; 
ii) keep RF tokens prompt-agnostic and let a prompt-conditioned input glue layer route the same tokens to prompt-relevant evidence; 
and iii) supervise the input glue layer with shared physical evidence slots, prompt-conditioned rendering, and counterfactual prompts to enforce question-evidence matching.


\subsection{Design Challenges}
\label{sec:challenges}

These principles translate into three technical challenges.

\paragraph{\textbf{C1: Discriminative yet physically faithful RF tokenization.}}
Raw I/Q sequences are long, high-dimensional, heterogeneous across tasks, and phase-sensitive.
Direct processing can cause memory explosion, while aggressive compression can destroy phase and fine-grained temporal structure.
The tokenizer must produce compact RF tokens that retain task-discriminative physical details.

\paragraph{\textbf{C2: Prompt-conditioned projection under a fixed RF token budget.}}
Because the RF token sequence is identical for all prompts, the glue layer mapper must use the prompt to select salient waveform evidence from the same token set.
A naive linear or MLP projection can collapse into a shallow classifier or ignore the instruction; the input glue layer must modulate its queries and attention over RF tokens, suppress redundancy, and preserve contextual alignment with the frozen LLM.

\paragraph{\textbf{C3: Evidence-slot supervision for prompt-conditioned routing.}}
A single interface must cover signal-level cognition and weak, task-specific sensing patterns.
Hard labels can induce overfitting and poor zero-shot behavior; cognition and sensing labels are heterogeneous.
We therefore share a set of physical evidence slots across prompts and render only the evidence requested by each prompt, with held-out prompt templates and counterfactual prompt--answer mismatches during training.
This turns tasks into prompt-conditioned evidence routing rather than label or template memorization. 

These challenges are addressed in Section \ref{sec:method} by a complex-valued CNN tokenizer (C1), a prompt-conditioned dual-attention input glue layer that modulates queries and biases attention over a single RF token sequence (C2), and evidence-slot supervision with prompt-conditioned rendering and counterfactual prompt training (C3).    
\section{Method}
\label{sec:method}


\begin{figure*}[t]
  \centering
  \includegraphics[width=\linewidth]{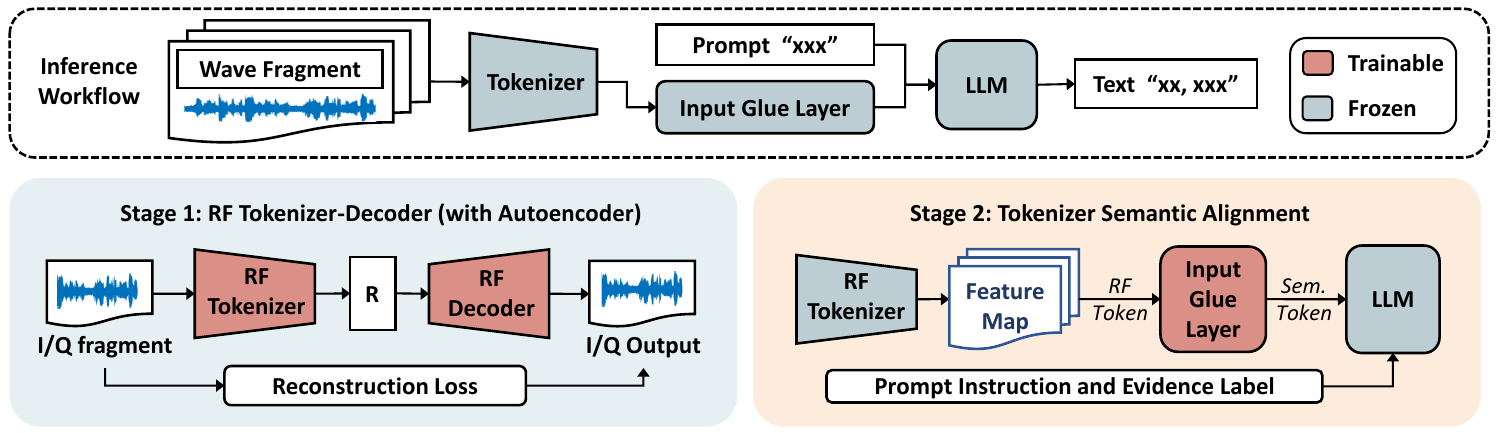}
  \caption{Overview of the frozen-LLM RF interface. Raw complex-valued I/Q is encoded by a pretrained RF tokenizer into a prompt-agnostic RF token sequence. A prompt-conditioned glue layer then uses query-based cross-/self-attention with lightweight prompt modulation to route these tokens into a frozen LLM's semantic space, which generates answers for signal cognition and wireless sensing. The tokenizer and LLM are frozen downstream; only the mapper is trained.}
  \label{fig:framework}
\end{figure*}

\subsection{Framework}
\label{sec:framework}

Fig. \ref{fig:framework} illustrates the proposed frozen-LLM RF interface. 
Using the notation in Section \ref{sec:motiv}, a \emph{complex-valued RF tokenizer} maps a raw complex-valued I/Q sequence $x$ to a compact, prompt-agnostic RF token sequence $R=f_{\text{tok}}(x)$, and a \emph{prompt-conditioned glue layer} maps $(R,q)$ into the semantic embedding space of a frozen LLM, $z=g_{\theta}(R,q)$.
The frozen LLM then performs conditional inference for the given instruction $q$.
The LLM is frozen throughout; the tokenizer is pretrained and frozen, and only the lightweight glue layer is trained for downstream cognition and sensing.
Guided by C1-C3, the following subsections detail the tokenizer, the glue layer, and evidence-slot supervision.


\subsection{Complex-Valued RF Tokenization}
\label{sec:encoder}

To address \textbf{Challenge 1}, we operate directly on complex-valued I/Q samples rather than converting them to spectrograms.
The tokenizer is trained under an autoencoder (AE) paradigm to obtain a semantics-agnostic and physically faithful latent space before downstream alignment.
This pretraining is crucial: it forces the latent \(R\) to expose the intrinsic waveform characteristics (amplitude, phase, envelope, temporal transitions, and time-frequency structure) without being biased toward any downstream label set.
Only the encoder is retained after pretraining; the decoder is discarded, so it does not affect downstream inference cost.

Let \(W\) denote an input I/Q segment.
The AE consists of a tokenizer \(R=f_{\text{tok}}(W)\) and a decoder \(W'=f_{\text{dec}}(R)\).
To preserve physical fidelity, we train it with a multi-domain reconstruction loss:
\begin{equation}
\begin{split}
\mathcal{L}_{\text{AE}} ={} & \lambda_1 \mathcal{L}_{\text{complex}}
+ \lambda_2 \mathcal{L}_{\text{env}} + \lambda_3 \mathcal{L}_{\text{phase}} \\
& + \lambda_4 \mathcal{L}_{\text{diff}} + \lambda_5 \mathcal{L}_{\text{FFT}}
+ \lambda_6 \mathcal{L}_{\text{STFT}},
\end{split}
\label{eq:ae}
\end{equation}
where the terms penalize complex \(L_2\) error, envelope distortion, phase error, temporal first-order difference, global Fast Fourier Transform (FFT) error, and Short-Time Fourier Transform (STFT) error, respectively.
This objective encourages \(R\) to retain both global spectral structure and local phase/temporal details that are easily lost under magnitude-only or aggressive compression pipelines.

As shown in Fig. \ref{fig:encoder}, the tokenizer uses multi-branch complex-valued convolutions with logarithmically scaled receptive fields to capture multi-scale temporal dependencies without rigid STFT windowing.
Dilated convolutions expand the receptive field with limited parameters.
The tokenizer proceeds in three stages:
i) \emph{extraction}, where parallel complex convolutions capture multi-scale time-frequency dynamics while preserving temporal alignment;
ii) \emph{aggregation}, where stacked multi-scale feature maps are fused by 2D complex convolutions;
and iii) \emph{downsampling}, where a dual-path topology combines a non-linear branch \(\mathrm{out_1}\) and a linear bias-free branch \(\mathrm{sc_1}\):
\begin{equation}
    R = \mathrm{GeLU}_{\text{complex}}(\mathrm{out_1} + \mathrm{sc_1}).
    \label{eq:downsample}
\end{equation}
The linear shortcut preserves linear phase and high-frequency details that non-linear activations may distort, while enabling aggressive temporal compression.
The resulting latent \(R\) is a compact complex feature map that serves as the prompt-agnostic RF token sequence for downstream mapping.

The decoder mirrors this design with a coarse-to-fine complex upsampling pipeline. 
It uses complex sub-pixel rearrangement to avoid checkerboard artifacts, a residual depthwise smoothing convolution to suppress boundary discontinuities introduced by rearrangement, and deep complex residual blocks for cross-channel interaction and fine-grained waveform reconstruction. 
These design choices make the AE reconstruction physically faithful rather than merely pixel-wise accurate, which in turn regularizes the encoder to preserve phase and temporal continuity in \(R\).


\begin{figure}[t]
  \centering
 \includegraphics[width=0.99\linewidth]{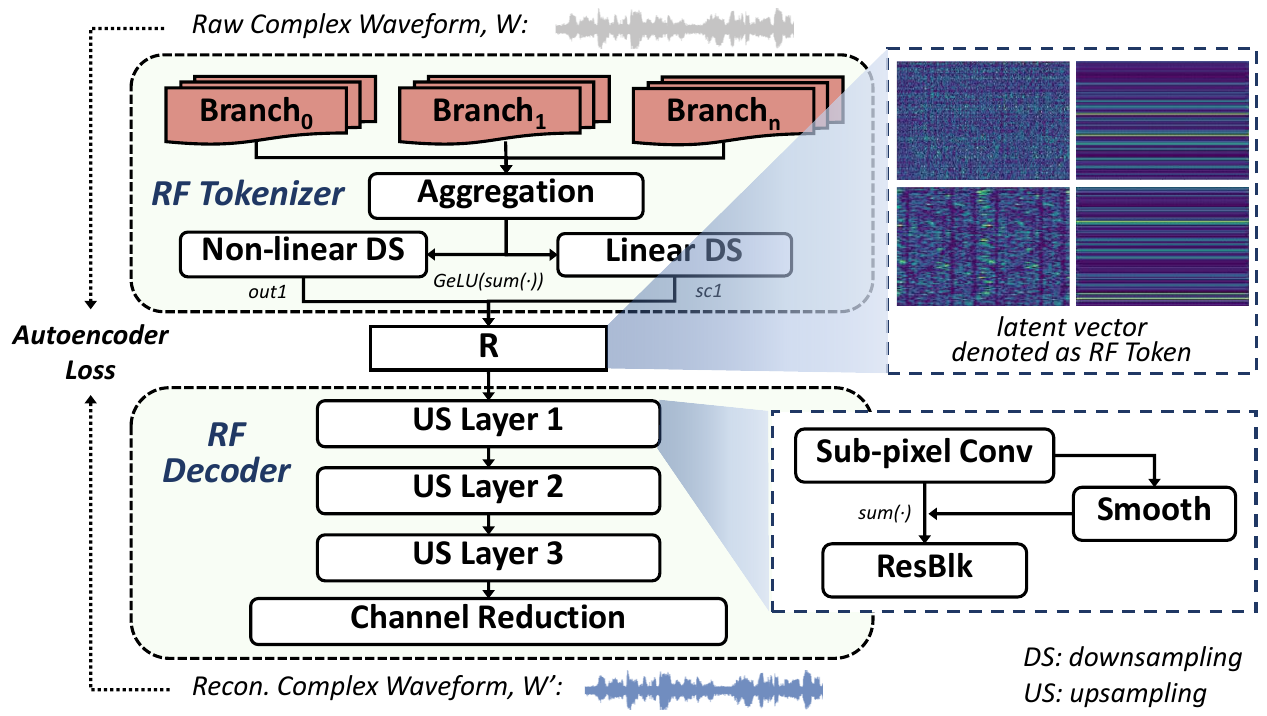}
   \caption{Complex-valued RF autoencoder. The tokenizer maps raw I/Q to RF tokens via multi-branch complex convolutions, multi-scale aggregation, and dual-path downsampling with a linear phase-preserving shortcut; the decoder reconstructs the waveform. A multi-domain reconstruction loss enforces physical fidelity.}
   \label{fig:encoder}
\end{figure}

\subsection{Prompt-Conditioned Input Glue Layer}
\label{sec:mapper}

To address \textbf{Challenge 2}, the input glue layer (mapper) must compress a large, redundant RF feature map into a small set of semantic tokens while letting the prompt decide which physical evidence to expose. 
We therefore use a small set of learnable queries as evidence extractors: cross-attention lets each query aggregate prompt-relevant information from the RF tokens, and self-attention lets queries communicate and remove redundancy. 
The prompt never changes the RF tokens; it only i) modulates the queries and ii) biases cross-attention, so the same RF token sequence is routed differently for different questions.

A naive linear or MLP projection tends to collapse into a shallow classifier or ignore the instruction, because the encoded feature map is large and redundant.
As shown in Fig. \ref{fig:mapper}, the mapper first converts the complex feature map into a real-valued representation and introduces a small set of learnable query tokens.
Let \(e_q\) denote the pooled embedding of instruction \(q\) from the frozen LLM's embedding layer.
We modulate the learnable queries by
\begin{equation}
    Q_i = Q_i^0 \odot \bigl(1+\gamma(e_q)\bigr) + \beta(e_q),
\end{equation}
where \(\gamma(\cdot)\) and \(\beta(\cdot)\) are lightweight MLPs, so that different prompts ask different questions of the same RF tokens.
Through cross-attention, the queries extract prompt-relevant information from the RF feature map.

To explicitly control which RF token regions are attended to, we add a low-rank prompt-conditioned bias to the cross-attention logits:
\begin{equation}
    \alpha_{ij}
    = \operatorname{softmax}_j
    \left(
        \frac{Q_i^\top k_j}{\sqrt{d}} + b_{ij}(e_q)
    \right),
\end{equation}
\begin{equation}
    b_{ij}(e_q)=u_i(e_q)^\top v_j,
\end{equation}
where \(v_j\) are learnable RF-position bases and \(u_i(e_q)\) are prompt-conditioned coefficients.
Self-attention then aligns the queries internally and removes redundancy.
Two MLP layers project the resulting tokens into the LLM embedding dimension, producing semantic tokens
\begin{equation}
    z=g_{\theta}(R,q).
\end{equation}
Residual connections are used in both attention layers to stabilize training.
The mapper is lightweight and is the only component trained for downstream tasks, while the RF tokenizer and the LLM remain frozen.

\begin{figure}[t]
  \centering
    \includegraphics[width=0.99\linewidth]{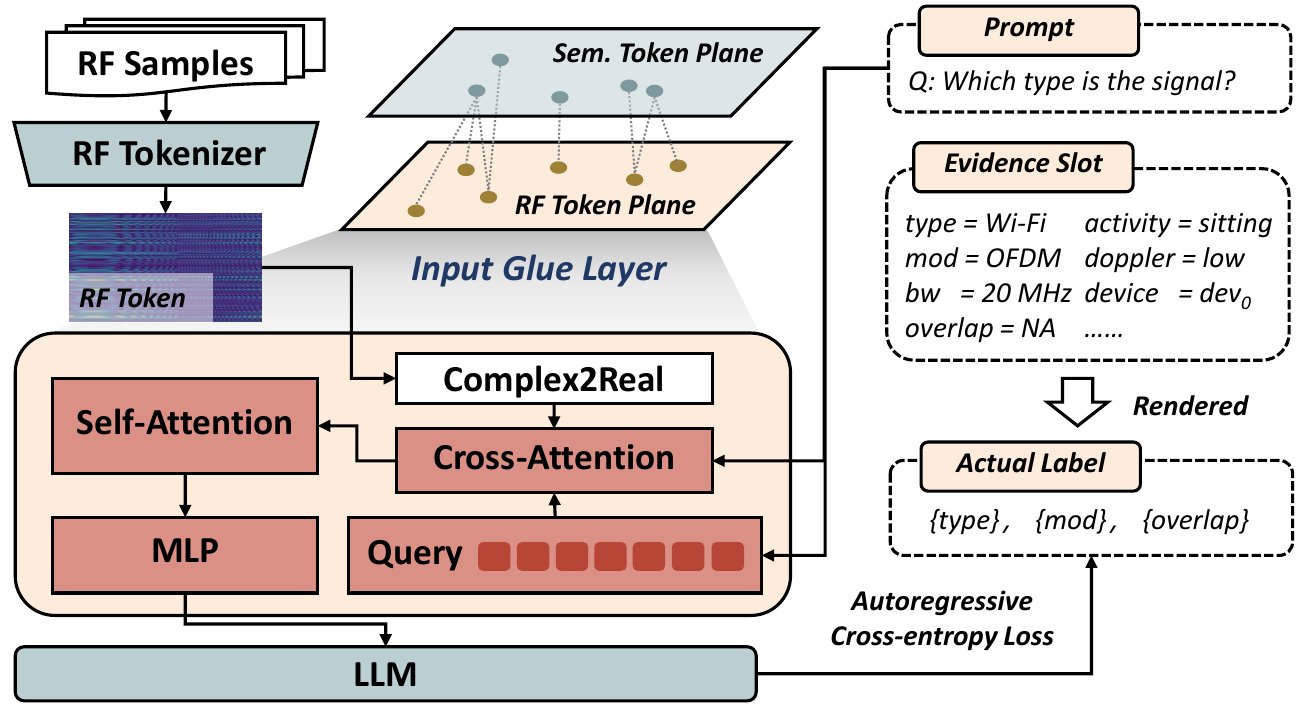}

   \caption{Prompt-conditioned glue layer. Learnable queries perform cross-attention over prompt-agnostic RF tokens and self-attention for alignment, followed by an MLP projection into a frozen LLM. The prompt embedding only modulates the queries and biases cross-attention, routing the same RF tokens to prompt-relevant evidence.}
   \label{fig:mapper}
\end{figure}


\subsection{Evidence-Slot Supervision and Training}
\label{sec:training}

To address \textbf{Challenge 3}, we replace one-hot labels with shared evidence-slot supervision.
For each waveform, we define a set of prompt-independent physical evidence slots drawn from existing dataset labels: \{\texttt{protocol type}, \texttt{duration}, \texttt{center frequency}, \texttt{modulation}, \texttt{bandwidth}, \texttt{overlap}, \texttt{activity}, \texttt{doppler}, \texttt{device}\}, covering signal, sensing, and device attributes.
These slots require no additional manual annotation; they are derived from the labels and metadata already provided by the datasets.
Each prompt is represented by a schema of \{\texttt{intent}, \texttt{requested evidence}, \texttt{output format}, \texttt{constraints}\}, and the training target is rendered by selecting only the slots requested by that prompt.
Thus, all prompts for the same waveform share the same underlying slot values; they differ only in which evidence is requested and how it is rendered, rather than in independently written answer templates.

We separate prompt templates between training and testing: training uses one set of templates, while evaluation uses held-out templates with the same slot values.
This prevents the mapper from memorizing answer templates and encourages it to route prompt-relevant physical evidence to the frozen LLM.

Training proceeds in two stages.
Stage 1 pretrains the tokenizer--decoder AE with \(\mathcal{L}_{\text{AE}}\); the decoder is then discarded and the tokenizer is frozen.
Stage 2 freezes the pretrained tokenizer and the LLM, and optimizes only the mapper \(g_{\theta}\).
Given an input waveform \(x\), an instruction \(q\), and a target text sequence \(Y=(y_1,\dots,y_T)\), the semantic tokens are \(z=g_{\theta}(R,q)\) with \(R=f_{\text{tok}}(x)\).
The main objective is the autoregressive cross-entropy loss:
\begin{equation}
    \mathcal{L}_{\text{CE}}(\theta)
    = -\sum_{t=1}^{T}\log P_{\Phi_{\text{frozen}}}
    \left(y_t \mid y_{<t}, z, q\right),
    \label{eq:ce}
\end{equation}
where \(\Phi_{\text{frozen}}\) denotes the frozen LLM parameters.
Optionally, we add a slot-alignment loss and a counterfactual contrastive loss:
\begin{equation}
    \mathcal{L}
    = \mathcal{L}_{\text{CE}}
    + \lambda_1 \mathcal{L}_{\text{slot}}
    + \lambda_2 \mathcal{L}_{\text{cf}},
\end{equation}
where \(\mathcal{L}_{\text{slot}}\) aligns routed RF tokens with the embeddings of the requested evidence slots, and \(\mathcal{L}_{\text{cf}}\) separates matched and mismatched prompt-evidence pairs.
This objective trains the interface to perform prompt-conditioned evidence routing, rather than generating discrete labels or memorizing answer templates, and activates the frozen LLM's in-context reasoning.

\section{Experiments }
\label{sec:exper}

\subsection{Experimental Setup}

\textbf{Implementation details.}
We use Qwen2.5-3B-Instruct \cite{yang2024qwen2} as the LLM backbone and keep it frozen throughout. 
The complex-valued RF tokenizer is pre-trained under the autoencoder objective with a learning rate of $1\times 10^{-4}$, batch size 16, and 200 epochs; after pre-training, the tokenizer is frozen for downstream tasks. 
The input glue layer is trained with a learning rate of $1\times 10^{-4}$, batch size 16, and 200 epochs. 
We use AdamW with a cosine learning rate scheduler for all stages. 
All experiments run on a single server with 8 NVIDIA A100 (80 GB) GPUs. 
Only the glue layer is optimized for downstream cognition and sensing; the LLM and the pre-trained encoder remain frozen.

\textbf{Baselines.}
We compare with three RF-LLM baselines.
1) \textbf{RAW \cite{bai2025qwen25vl}}: Qwen2.5-VL-3B-Instruct without RF-specific pre-training; raw I/Q is converted to a single-channel magnitude spectrogram (FFT size 512, Blackman window 512, hop 512) and fed to the vision encoder.
2) \textbf{RF-GPT \cite{RFGPT_arXiv2602}}: Qwen2.5-VL-3B-Instruct fine-tuned on RF data, using $512\times512$ spectrograms and non-overlapping $14\times14$ patches.
3) \textbf{MERLIN \cite{MERLIN_cvpr26}}: Qwen3-4B-Instruct-2507 with an EMind encoder and a 2-layer MLP projector, trained with full-model fine-tuning on EM data.
RAW and RF-GPT are vision-based; MERLIN is a fully fine-tuned RF-LLM. 
Our method keeps the LLM frozen and trains only a lightweight interface, so the comparison is intentionally asymmetric and is reported per task.

\textbf{Dataset and Benchmarks.}    
We use below public resources.
1) \textbf{SpaceNet}: real-world raw I/Q with multi-signal overlap and 14 protocol classes, covering 2400--2483.5 MHz, 5--80 MS/s, and 20--200 ms. 
It contains 7.5k training and 2.5k testing samples; 
we use a 20\% subset (1.5k / 0.5k) for training and evaluation.
2) \textbf{EM-Bench \cite{MERLIN_cvpr26}}: 4,200 expert-validated QA pairs across 14 sub-tasks spanning perception and reasoning; 
we use its strategy-reasoning split (RJS, CJS, Anti-RJ, Anti-CJ) to evaluate high-level RF reasoning.
3) \textbf{ORACLE \cite{ORACLE_infocom19,ORACLE_toccn20}}: raw I/Q recordings from 16 X310 USRP transmitters with a B210 receiver, covering distances from 2 ft to 64 ft (29.2 GB); 
we use an 8:2 train/test split for RF fingerprinting. All three datasets are public and used under their original protocols.
4) UT-HAR \cite{UT_HAR_ieeecm17, yang2023benchmark}: designed for indoor human action analysis and classification, covering seven action classes: lie down, fall, walk, pickup, run, sit down, and stand up. It comprises 3,977 traces for training and 996 traces for testing. 


\subsection{Main Results}

\subsubsection{Signal Cognition}

We evaluate protocol classification on SpaceNet dataset under class imbalance, reporting Overall Accuracy (OA) and Macro Accuracy (MA), and also report OA on each baseline's own custom dataset.
As shown in Fig. \ref{fig:protocol}, all methods exceed 87\% on their custom datasets, but our method outperforms RAW by 55.9/56.9 pp and RF-GPT by 55.8/51.8 pp on Public OA/Public-macro, respectively, and exceeds fine-tuned solution MERLIN by 5 pp on Public OA while keeping the LLM frozen.

\begin{figure}[t]
  \centering
   \includegraphics[width=0.97\linewidth]{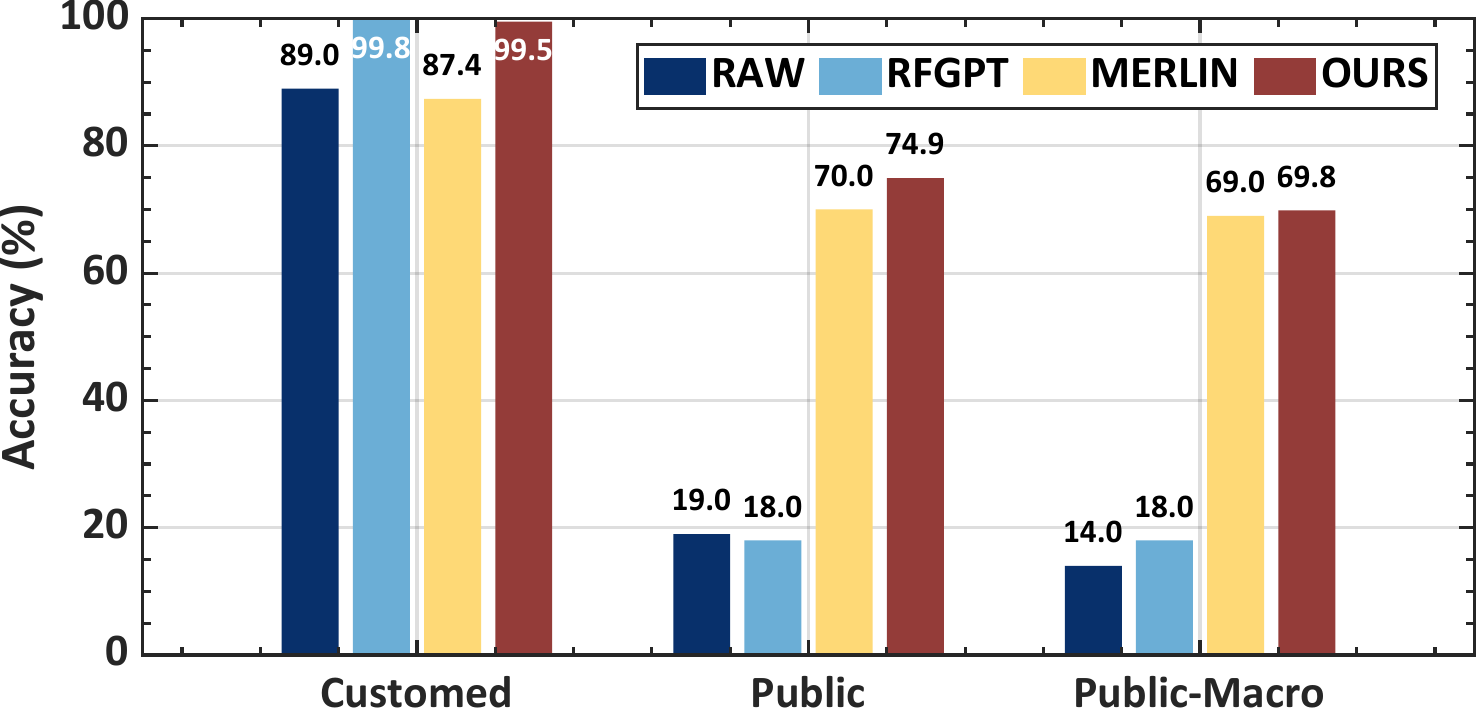}
   \caption{Protocol classification accuracy. Custom: OA on each baseline's own custom dataset; Public: OA on SpaceNet; Public-macro: MA on SpaceNet.}
   \label{fig:protocol}
\end{figure}


\subsubsection{EM-Benchmark}

We evaluate strategy reasoning on EM-Bench over RJS, CJS, Anti-RJ, and Anti-CJ, reporting ROUGE-L/BLEU in Tab. \ref{tab:reasoning_results}. 
OURS outperforms both vision-based baselines RAW and RF-GPT on all four sub-tasks and both metrics. 
Against the fully fine-tuned MERLIN, results are mixed: MERLIN is stronger on RJS/CJS and Anti-CJ ROUGE-L, while OURS improves Anti-RJ BLEU from 0.077 to 0.130 (+68.8\%) and narrows Anti-CJ BLEU to 0.135 vs. 0.153. 
This is expected because MERLIN updates the full model on EM data, whereas OURS trains only the mapper with the LLM and tokenizer frozen. 
The pattern delineates the current boundary of the frozen interface: prompt-conditioned evidence routing is effective, but open-ended strategy synthesis can still benefit from LLM adaptation; we therefore view the two paradigms as complementary.


\begin{table}[!t]
\centering
\caption{Results of strategy generation on EM-Bench among four tasks (Rouge-L/BLEU)}
\label{tab:reasoning_results}
\setlength{\tabcolsep}{3.0pt}
\resizebox{\columnwidth}{!}{ 
\small 
\begin{tabular}{lcccc}
\toprule
\textbf{Model} & \textbf{RJS} & \textbf{CJS} & \textbf{Anti-RJ} & \textbf{Anti-CJ} \\
\midrule
RAW & 0.13 / 0.008 & 0.09 / 0.004 & 0.09 / 0.003 & 0.09 / 0.002 \\
RFGPT & 0.17 / 0.066 & 0.05 / 0.008 & 0.01 / 0.031 & 0.11 / 0.031 \\
MERLIN & 0.41 / 0.214 & 0.41 / 0.080 & 0.28 / 0.077 & 0.45 / 0.153 \\
\midrule 
\textbf{OURS} & \textbf{0.21 / 0.070} & \textbf{0.19 / 0.043} & \textbf{0.24 / 0.130} & \textbf{0.32 / 0.135} \\
\bottomrule 
\end{tabular}%
}
\end{table}

\subsubsection{Wireless Sensing}

We evaluate ORACLE at a fixed 2\,ft distance and across 2--62\,ft; Fig. \ref{fig:sensing_rf} reports the confusion matrices.
At 2\,ft, the frozen interface reaches 83.81\% overall and 82.15\% macro accuracy with a near-diagonal confusion matrix.
Across 2-62\,ft, it retains 79.62\% overall and 79.27\% macro accuracy, showing generalization to distance-induced shift without updating the LLM or tokenizer.

UT-HAR provides CSI rather than raw I/Q. 
To test interface compatibility, we synthesize I/Q by interpolating CSI onto LTS/LTF symbols and also feed CSI directly to the mapper.
Direct CSI reaches 93.20\% overall and 90.61\% macro accuracy, while synthesized I/Q reaches 87.34\% and 84.13\%; the gap likely stems from using 128 of 250 time units and partial-frame loading.
Synthetic I/Q only approximates raw baseband, and direct CSI remains stronger. 
We therefore view this as a compatibility check rather than an equivalence claim; a real raw-I/Q evaluation on CSI-based sensing datasets is left for future work.



\begin{figure}
  \centering
  \begin{subfigure}{0.48\linewidth}
    \includegraphics[width=0.97\linewidth]{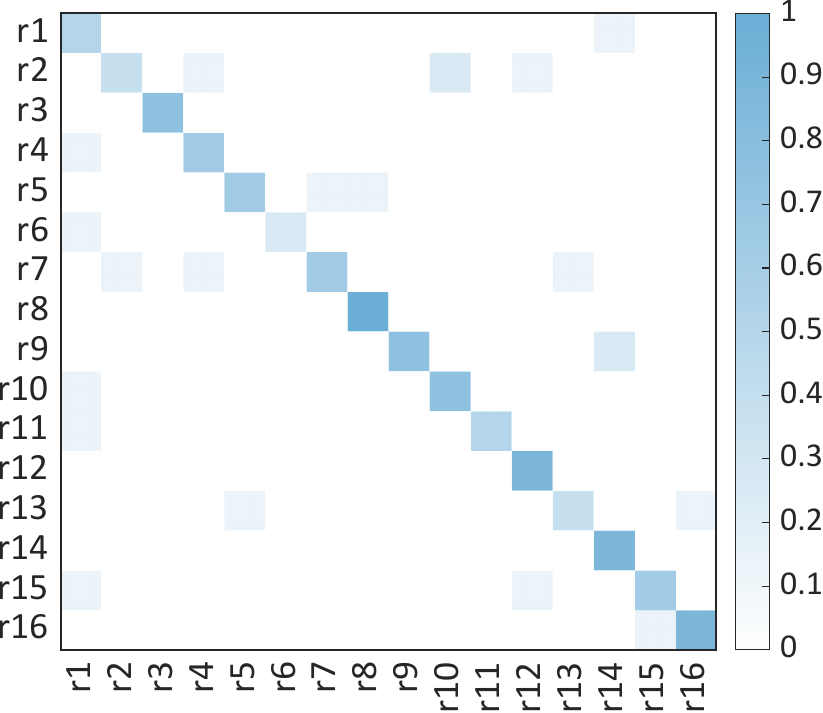}
    \caption{2 ft only.}
    \label{fig:sensing_rf_a}
  \end{subfigure}
  \hfill
  \begin{subfigure}{0.48\linewidth}
    \includegraphics[width=0.97\linewidth]{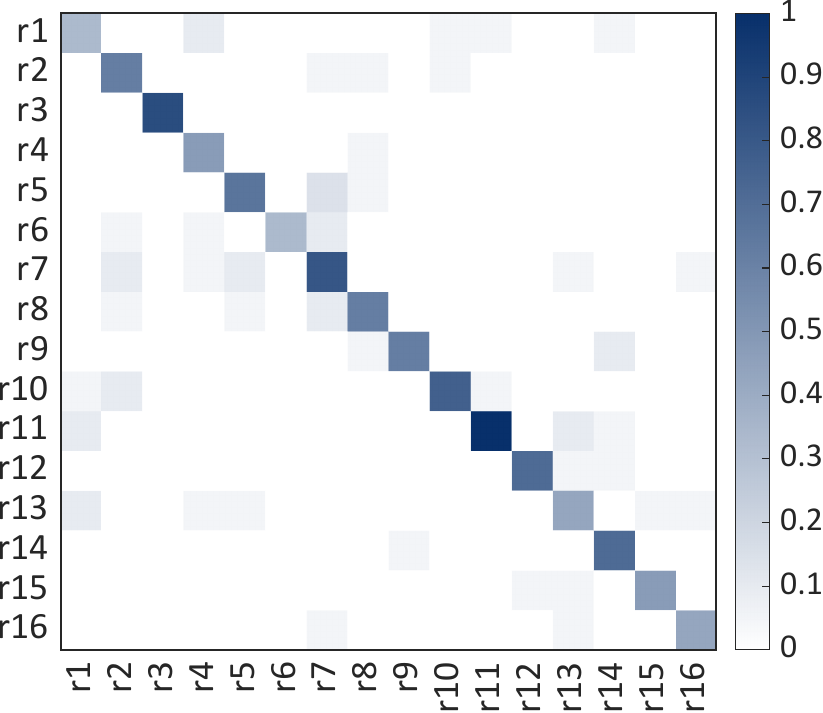}
    \caption{from 2 ft to 62 ft.}
    \label{fig:sensing_rf_b}
  \end{subfigure}
  \caption{Accuracy confusion matrix of RF fingerprint identity classification at different measured distances.}
  \label{fig:sensing_rf}
\end{figure}

\begin{figure}
  \centering
  \begin{subfigure}{0.48\linewidth}
    \includegraphics[width=0.97\linewidth]{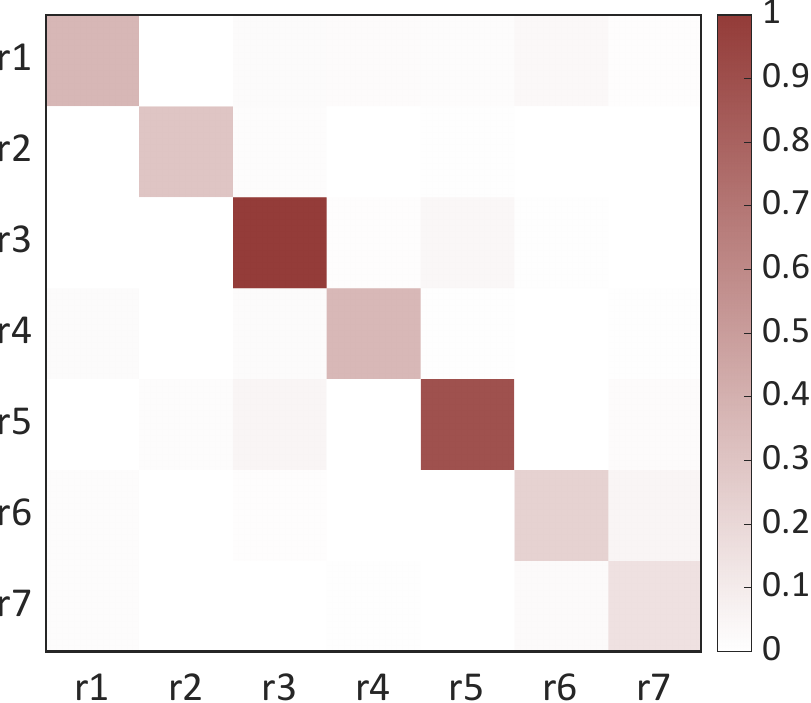}\label{fig:sensing_har_a}
    \caption{Synthesized raw I/Q input.}
  \end{subfigure}
  \hfill
  \begin{subfigure}{0.48\linewidth}
    \includegraphics[width=0.97\linewidth]{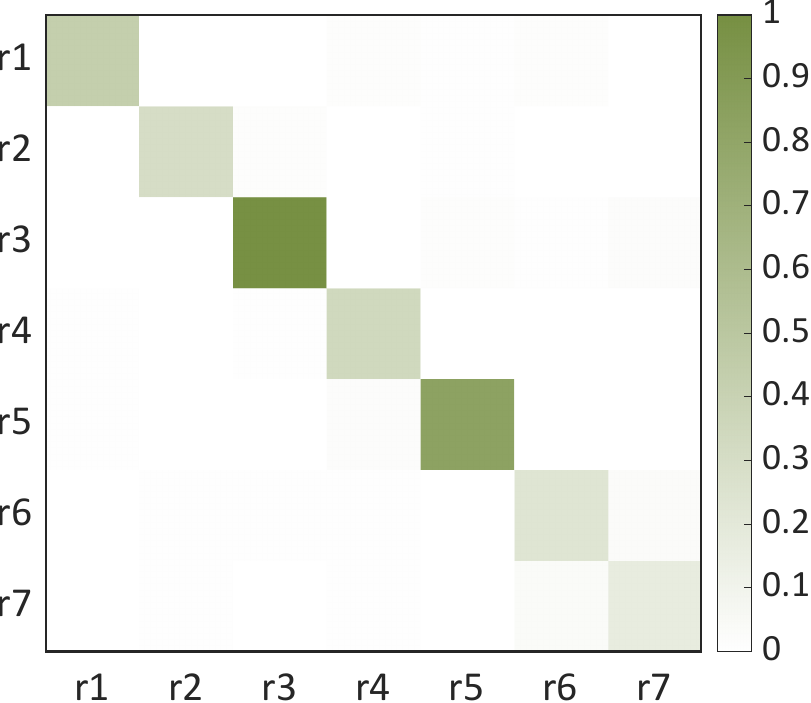}\label{fig:sensing_har_b}
    \caption{Raw CSI input.}
  \end{subfigure}
  \caption{Accuracy confusion matrix of human activity recognition under two input formats.}
  \label{fig:sensing_har}
\end{figure}


\subsection{Ablation Study}

We ablate one component at a time. 
Metrics are SpaceNet OA, ORACLE OA, unseen-overlap OA, and held-out prompt OA (all in \%); 
``/'' denotes not evaluated. Qwen3-4B is comparable to Qwen2.5-3B, so the bottleneck is not LLM-specific. 
Spectrogram+ViT and Transformer on I/Q drop sharply (ORACLE 6.5/44.8), confirming the need for complex tokenization; they are not evaluated on the generalization splits. 
MLP and Q-Former-style mappers also perform poorly, showing that attention-based routing is necessary.
Without prompt conditioning, in-domain accuracy is nearly unchanged (74.8 vs. 74.9; 82.6 vs. 83.8) but held-out prompt OA collapses (43.0 vs. 65.6), isolating prompt conditioning as the key factor. 
One-hot supervision is slightly worse in-domain (74.2 vs. 74.9) but clearly worse on unseen overlap (54.5 vs. 60.0) and held-out prompts (62.1 vs. 65.6), confirming the benefit of evidence-slot supervision.

\begin{table}[t]
\centering
\caption{Ablation on backbone, tokenizer, glue layer, and supervision. After the full model, successive blocks separated by rules vary one component in order: backbone, tokenizer, glue layer, and supervision. Only the listed factor is varied.}
\label{tab:ablation}
\setlength{\tabcolsep}{3.5pt}
\small
\resizebox{\columnwidth}{!}{%
\begin{tabular}{lcccc}
\toprule
\textbf{Variant} & \textbf{SpaceNet} & \textbf{ORACLE} & \textbf{Unseen} & \textbf{Held-out} \\
                 & \textbf{OA}       & \textbf{OA}     & \textbf{overlap} & \textbf{prompt} \\
\midrule
\textbf{Full model (Qwen2.5-3B)} & 74.9 & 83.8 & 60.0 & 65.6 \\
\midrule
Ours w/ Qwen3-4B & 73.6 & 83.6 & 58.5 & 65.2 \\
\midrule
Spectrogram + ViT    & 18.0 & 6.5 & / & / \\
Transformer on I/Q   & 63.9 & 44.8 & / & / \\
\midrule
MLP projector        & 45.0 & 12.5 & / & / \\
Q-Former-style mapper & 35.0 & 16.3 & / & / \\
Dual-attn w/o prompt & 74.8 & 82.6 & 56.5 & 43.0 \\
\midrule
One-hot              & 74.2 & 81.2 & 54.5 & 62.1 \\
\bottomrule
\end{tabular}%
}
\end{table}



\subsection{Computational Efficiency}
As shown in Table \ref{tab:runtime}, OURS optimizes only 5.24M parameters, far fewer than the fully fine-tuned RF-GPT (3.75B) and MERLIN (4.65B), while RAW requires no training; the LLM is frozen and only the lightweight RF tokenizer and mapper are trained.
OURS also uses the least inference memory, as it keeps the LLM frozen and uses a compact RF tokenizer.
Its latency is lower than the two vision-based baselines but higher than fully fine-tuned MERLIN, due to the complex-valued tokenizer and dual-attention mapper; this overhead is the cost of avoiding LLM updates while retaining cross-task generalization.

\begin{table}[!t]
\centering
\caption{Computational cost. Trainable params count only optimized parameters; latency and memory are measured at inference with the same batch size; ratios are relative to OURS.}
\label{tab:runtime}
\setlength{\tabcolsep}{3.5pt}
\resizebox{\columnwidth}{!}{
\small
\begin{tabular}{lcccc}
\toprule
\textbf{Model} & \textbf{Trainable} & \textbf{Train mem.} & \textbf{Latency} & \textbf{Infer. mem.} \\
               & \textbf{params}    & \textbf{(GB)}      & \textbf{(ms)}    & \textbf{(MB)} \\
\midrule
RAW    & / & / & 11267 / 2.1$\times$ & 7693 / 1.3$\times$ \\
RF-GPT & 3.75B & 85.9 / 9.6$\times$ & 10509 / 1.9$\times$ & 7693 / 1.3$\times$ \\
MERLIN & 4.65B & 77.1 / 8.7$\times$ & 4275 / 0.8$\times$  & 7973 / 1.4$\times$ \\
\midrule
\textbf{OURS} & \textbf{5.24M} & \textbf{8.89 / 1.0$\times$} & \textbf{5409 / 1.0$\times$} & \textbf{6033 / 1.0$\times$} \\
\bottomrule
\end{tabular}
}
\end{table}


\section{Conclusion}
\label{sec:concl}

We revisited where adaptation should occur for RF-LLMs and argued that the bottleneck lies more in the input-side physical-semantic interface than in LLM capacity. 
We presented a frozen-LLM RF interface that keeps an RF tokenizer prompt-agnostic, maps raw complex-valued I/Q into a frozen LLM via a prompt-conditioned dual-attention mapper, and trains with evidence-slot supervision.
Experiments show competitive signal cognition, a unified raw-I/Q sensing evaluation, and strong parameter efficiency. 
The interface is most effective for evidence-routing and discriminative tasks; open-ended strategy generation remains a boundary and motivates future work.
\section*{LLM Usage Statement}
\label{sec:statement}

LLMs were used for text polishing, for assisting with data-plotting code, and for debugging implementation code. 
They were not used for ideation, identification of key challenges, method design, contribution formulation, result analysis, or drawing conceptual or structural diagrams. 
The authors designed the method and experiments, conducted all research, analyzed the results, and verified every statement, and figure in the paper.
{
    \small
    \bibliographystyle{ieeenat_fullname}
    \bibliography{v1_ref}
}

\clearpage
\setcounter{page}{1}
\maketitlesupplementary

This supplement provides dataset, benchmark, and deployment details only; it introduces no new experiments or claims. All numbers match the main paper.

\section*{A. Dataset and Benchmark Details}

\subsection*{A.1 SpaceNet}
SpaceNet is a public raw-I/Q dataset covering the 2400--2483.5\,MHz band. 
It contains 7,500 binary files, each storing an interleaved 16-bit floating-point I/Q sequence. The observation bandwidth equals the sampling rate, which is one of 5, 20, 30, 40, 50, and 80\,Ms/s; the observation duration is one of 20, 40, 60, 80, 100, and 150\,ms. 
The six sampling rates are roughly balanced (about 1,000--1,500 files each), and durations are dominated by 20\,ms (3,279 files), with the remaining five durations each contributing about 800 files. 
Each file contains between 1 and 8 signals that may overlap in time and frequency, and the 14 signal classes are grouped into seven categories for evaluation, with instance counts: Wi-Fi 6,908, BLE 6,979, ZigBee 7,017, LoRa 6,899, SRRC 3,468, AM 1,774, and FM 1,710. 
Each binary file has a paired JSON label file that lists, for every signal instance, its start and end frequencies (MHz), start and end times (ms), class index in $[0,13]$, and the observation frequency range of the file.

We do not feed the entire multi-signal observation directly. 
Instead, for each labeled signal instance, we crop the corresponding time-frequency region of interest (ROI) according to its start/end time and frequency, and feed the cropped complex I/Q segment to the tokenizer. 
This matches the input granularity of the RF-LLM baselines and isolates the interface from a separate detection stage. 
In a complete system, a front-end ROI extractor can perform this step; our focus is the interface after ROI extraction. 
The cropped ROIs are not clean: they still contain noise and overlapping interference from other signals, so the recognition task remains challenging rather than trivial. 
Each ROI is fixed to 8,192 samples, zero-padded when shorter and truncated when longer, and normalized to unit mean power. 
Since one file may yield multiple ROIs, we use the 20\% subset of the official 7.5k/2.5k split (1.5k for training and 0.5k for evaluation) and apply the same ROI extraction to both subsets.

Figs.~\ref{fig:supp_spacenet_1}--\ref{fig:supp_spacenet_3} show four representative files. 
In each figure, the upper half is the STFT magnitude of the full multi-signal observation, and the lower half is the STFT magnitude of the cropped ROI fed to the tokenizer. 
The ROI panels still contain residual noise and overlapping interference, which illustrates the difficulty of the cropped inputs.

\subsection*{A.2 EM-Bench}
EM-Bench is a public benchmark of 4,200 expert-validated question-answer pairs spanning 14 sub-tasks on electromagnetic signal perception and reasoning. 
We use its strategy-reasoning split, which contains four sub-tasks: 
RJS, CJS, Anti-RJ, and Anti-CJ. Each sub-task is formulated as visual question answering (VQA) in annotation format, with 300 samples per sub-task and an open-ended strategy answer type. 
The split targets strategy generation in electronic countermeasures, where an MLLM acts as an assistant to devise strategies to jam hostile signals or to counteract adversarial jamming. 
The four sub-tasks correspond to jamming and anti-jamming strategy generation in radar and communication contexts. 
We report ROUGE-L and BLEU against the reference answers, where higher is better. The same prompt templates and answer parsing are applied to all compared methods.

\subsection*{A.3 ORACLE}
ORACLE provides over-the-air raw I/Q recordings from 16 bit-similar USRP X310 transmitters, received by a single B210 radio. 
Each transmitter emits IEEE 802.11a-compliant frames with random payloads but identical address fields, sampled at 5\,MS/s at a center frequency of 2.45\,GHz. 
The transmitter-receiver separation ranges from 2\,ft to 62\,ft with a 6\,ft interval, and each radio contributes over 20 million samples.
The public release contains two datasets: Dataset~\#1 stores raw over-the-air I/Q samples, and Dataset~\#2 stores demodulated over-the-cable I/Q symbols under 16 IQ-imbalance configurations. We use Dataset~\#1 only. 

We feed raw I/Q, not demodulated symbols, so that the tokenizer receives the same physical-layer representation as in the other tasks. 
Because the tokenizer is trained on 8,192-sample segments, we slice each recording into consecutive non-overlapping segments of 8,192 complex samples and retain up to 16 segments per recording. 
This slicing is a length constraint of the current tokenizer, not a property of the task, and the same front-end segmentation can be applied to longer recordings. 
We follow the official protocol and use an 8:2 train/test split; the test set at 2\,ft and the across-distance test set (2-62\,ft) are reported separately in the main paper.

\subsection*{A.4 UT-HAR and Synthetic I/Q}
UT-HAR is an indoor Wi-Fi sensing dataset with 3,977 training and 996 test traces over seven activities (lie down, fall, walk, pickup, run, sit down, stand up). 
It provides channel state information (CSI) rather than raw I/Q, because most Wi-Fi sensing pipelines compress the received signal into CSI to reduce storage and preprocessing cost, and public raw-I/Q Wi-Fi sensing corpora remain scarce. 
To exercise the same raw-I/Q interface as in the other tasks, we synthesize an I/Q waveform from each CSI sample: we interpolate the CSI to the 128 subcarriers used by the LTS/LTF preamble symbols and load them onto a standard Wi-Fi frame, producing a complex baseband segment with the same preamble structure as a real packet. 
We also feed the CSI directly to the mapper as a compatibility check, as reported in the main paper.

We are explicit about the scope of this construction. 
The synthesized I/Q is a preamble-level approximation of a real over-the-air packet, not a recorded raw waveform: it does not model RF front-end impairments, per-packet automatic gain control, or channel aging across the full frame. 
The synthetic path is therefore used only to test whether the interface can operate on raw-I/Q-formatted Wi-Fi sensing inputs, and the direct-CSI path remains the stronger reference on this dataset. 
In a real deployment, the preamble segment we synthesize is exactly the part a front-end extractor would provide, and our interface can consume it without modification. 
Extending the evaluation to real raw-I/Q Wi-Fi sensing recordings is left for future work.


\section*{B. Implementation Details}
\label{sec:supp_impl}

All experiments use I/Q segments of length $L{=}8192$ to match the input length of the RF-LLM baselines, so that the comparison is controlled by the interface rather than by input padding or truncation. 
The tokenizer is not restricted to this length: it is fully convolutional along the temporal axis, and longer or variable-length inputs can be processed by adjusting only the final downsampling stride, without changing the LLM or the glue layer. 
All tensor shapes below are for $L{=}8192$ and latent dimension $d{=}160$. 
The LLM is frozen throughout; the tokenizer is pretrained and then frozen; only the glue layer is trained for downstream tasks.

\subsection*{B.1 Complex-Valued Tokenizer}
\label{sec:supp_encoder}

The tokenizer takes a raw complex-valued I/Q segment and produces a prompt-agnostic RF token sequence $R\in\mathbb{C}^{160\times 410}$. 
It first applies five parallel complex-valued 1D convolutions with kernel sizes $7,15,31,15,31$ and dilations $1,1,1,2,4$, each with 32 output channels, to cover multi-scale temporal receptive fields without rigid STFT windowing. 
The five branch outputs are stacked along a branch axis and fused by a complex 2D convolution with kernel $(5,1)$ into 64 channels. 
Two complex downsampling stages then reduce the temporal dimension: a complex 2D convolution with kernel $(1,4)$ and stride $4$, followed by a complex 2D convolution with kernel $(1,5)$ and stride $5$. 
Each downsampling stage is paired with a bias-free linear shortcut of the same kernel and stride, and the residual sum is passed through a complex-valued GELU that applies GELU to the magnitude while preserving the phase. 
The output is a compact complex feature map, which is the only representation passed to the glue layer.

\subsection*{B.2 Complex-Valued Decoder}
\label{sec:supp_decoder}

The decoder mirrors the tokenizer with three coarse-to-fine complex upsampling stages. 
It uses complex sub-pixel rearrangement to avoid checkerboard artifacts, a residual depthwise smoothing convolution to suppress boundary discontinuities introduced by rearrangement, and complex residual blocks for cross-channel interaction. 
A final channel-reduction layer maps the features back to a single complex channel to reconstruct the waveform. 
The decoder is trained jointly with the tokenizer under the multi-domain reconstruction objective and is discarded after autoencoder pretraining, so it does not affect downstream inference cost.

\subsection*{B.3 Prompt-Conditioned Glue Layer}
\label{sec:supp_glue}

The glue layer maps the complex RF token sequence and a task instruction into $32$ semantic tokens in the frozen LLM's embedding space. 
The complex feature map is converted into a real-valued token sequence of dimension $2d{=}320$. 
A set of $32$ learnable query tokens is modulated by the prompt embedding, obtained by mean-pooling the frozen LLM's token embeddings of the instruction, through two lightweight MLPs that produce a per-dimension scale and bias. 
The modulated queries then perform cross-attention over the RF tokens with $8$ heads, followed by a residual connection and LayerNorm. 
A self-attention layer aligns the queries internally; its output is gated by a sigmoid MLP of the prompt embedding before the residual and LayerNorm, so that different instructions can suppress or amplify different query directions. 
Finally, a two-layer MLP ($320\!\rightarrow\!1280\!\rightarrow\!d_{\mathrm{LLM}}$, GELU, dropout $0.1$) followed by LayerNorm produces the $32$ semantic tokens, which are prepended to the prompt embeddings and fed to the frozen LLM. 
The instruction never modifies the RF tokens; it only modulates the queries and the self-attention gate.

\subsection*{B.4 RF Token Visualization}
\label{sec:supp_token_viz}

Figs.~\ref{fig:supp_token_1}--\ref{fig:supp_token_4} show four representative I/Q segments. 
For each segment, the upper half is the STFT magnitude spectrogram of the raw complex-valued input, and the lower half is the magnitude heatmap of the tokenizer output $R\in\mathbb{C}^{160\times 410}$, with $410$ temporal positions on the horizontal axis and $160$ latent channels on the vertical axis. 
The heatmaps display $|R|$ with each sample normalized to $[0,1]$ for visualization only; no additional projection or classifier is applied. 
The figures are qualitative views of the tokenizer output and are not used to support any quantitative claim.

\begin{figure*}[t]
  \centering
   \includegraphics[width=0.95\linewidth]{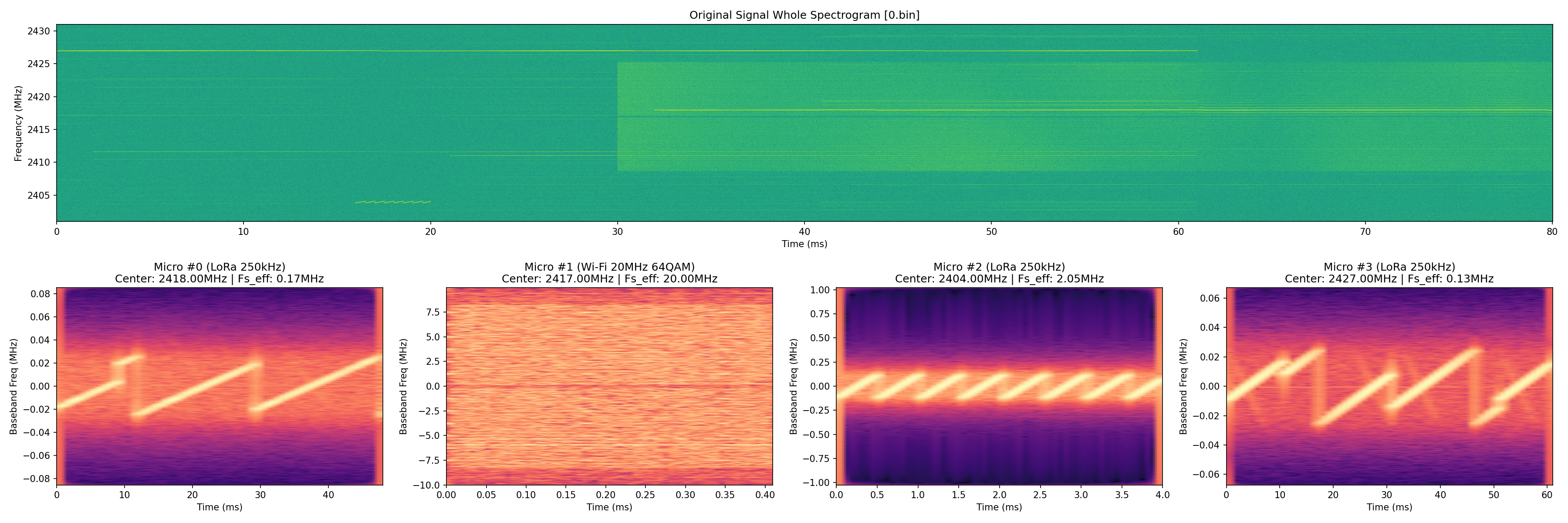}
   \caption{SpaceNet example 1. Top: STFT magnitude of the full multi-signal observation. Bottom: STFT magnitude of the cropped ROI fed to the tokenizer, which still contains residual noise and overlapping interference.}
   \label{fig:supp_spacenet_1}
\end{figure*}


\begin{figure*}[t]
  \centering
   \includegraphics[width=0.95\linewidth]{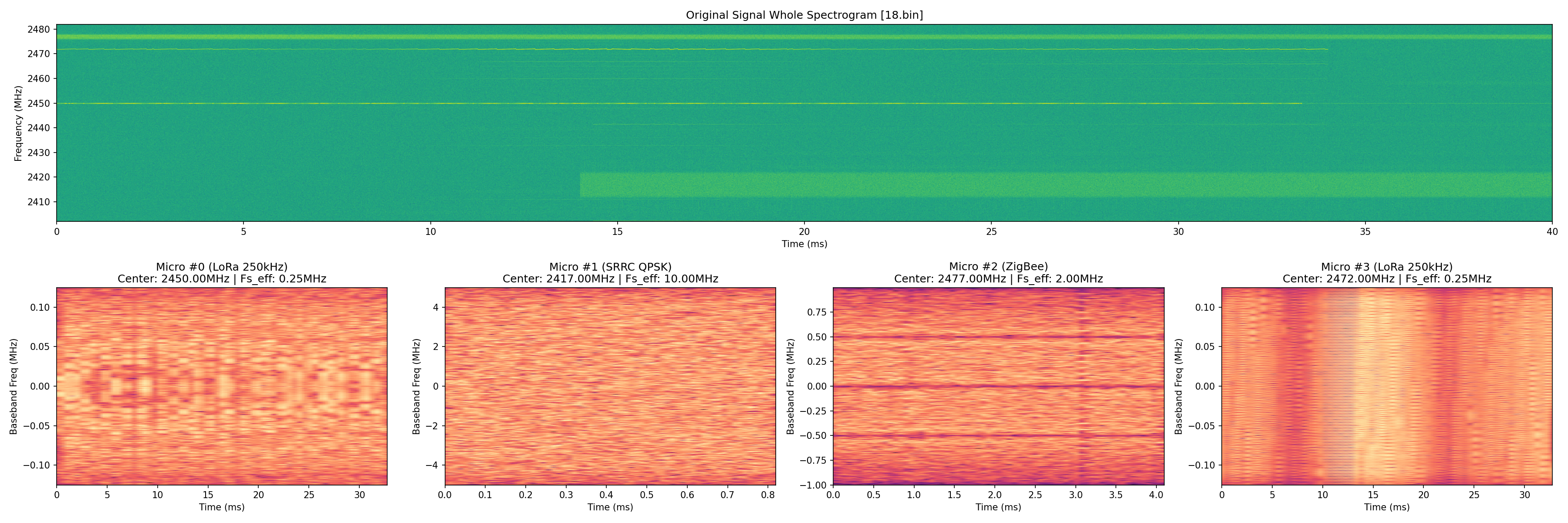}
   \caption{SpaceNet example 2. Top: STFT magnitude of the full multi-signal observation. Bottom: STFT magnitude of the cropped ROI fed to the tokenizer, which still contains residual noise and overlapping interference.}
   \label{fig:supp_spacenet_2}
\end{figure*}

\begin{figure*}[t]
  \centering
   \includegraphics[width=0.95\linewidth]{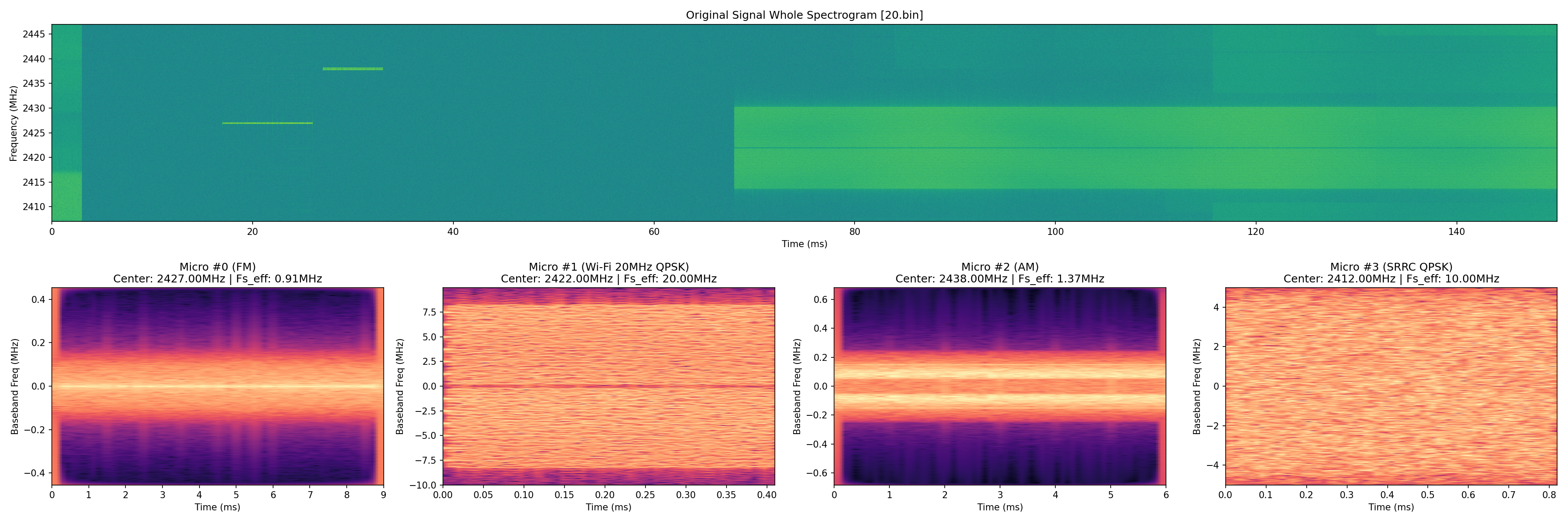}
   \caption{SpaceNet example 3. Top: STFT magnitude of the full multi-signal observation. Bottom: STFT magnitude of the cropped ROI fed to the tokenizer, which still contains residual noise and overlapping interference.}
   \label{fig:supp_spacenet_3}
\end{figure*}

\begin{figure}[t]
  \centering
   \includegraphics[width=0.95\linewidth]{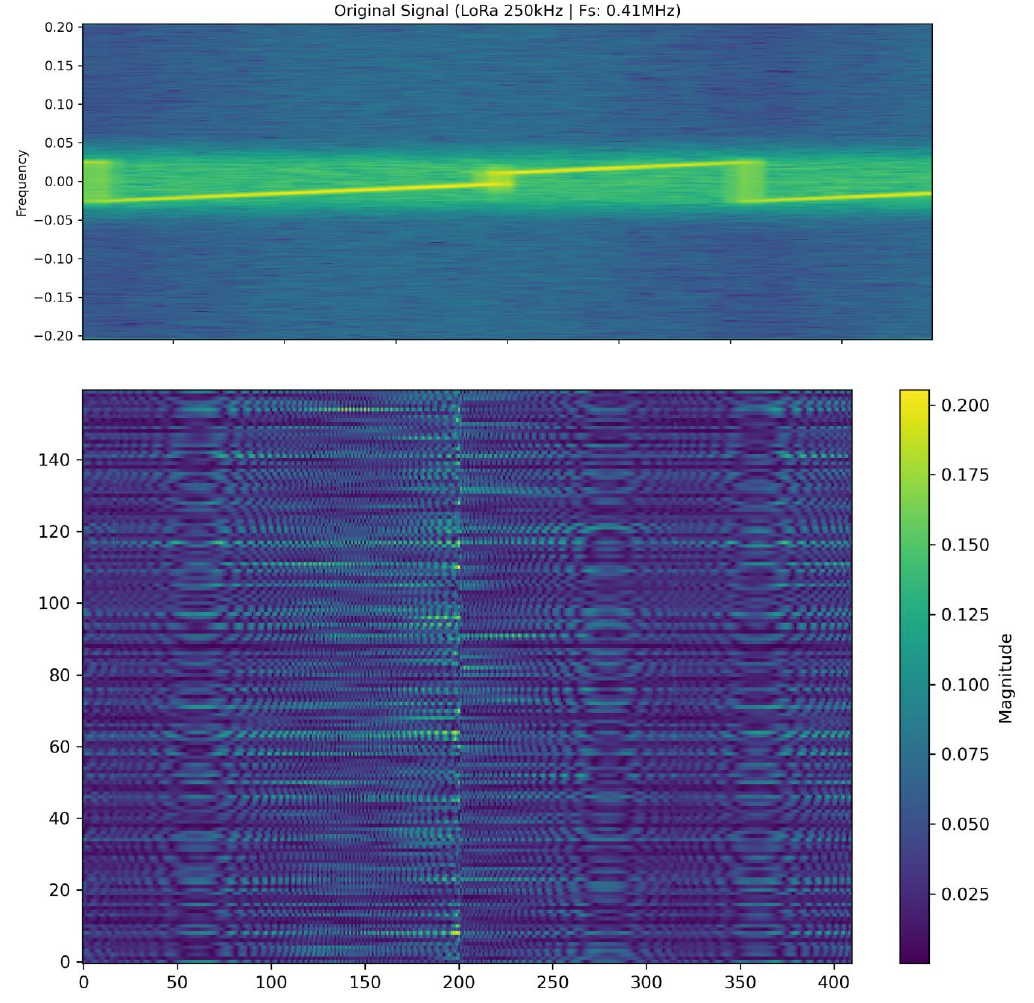}
   \caption{RF token example 1. Top: STFT magnitude of the raw complex-valued I/Q input. Bottom: magnitude heatmap of the tokenizer output.}
   \label{fig:supp_token_1}
\end{figure}

\begin{figure}[t]
  \centering
   \includegraphics[width=0.95\linewidth]{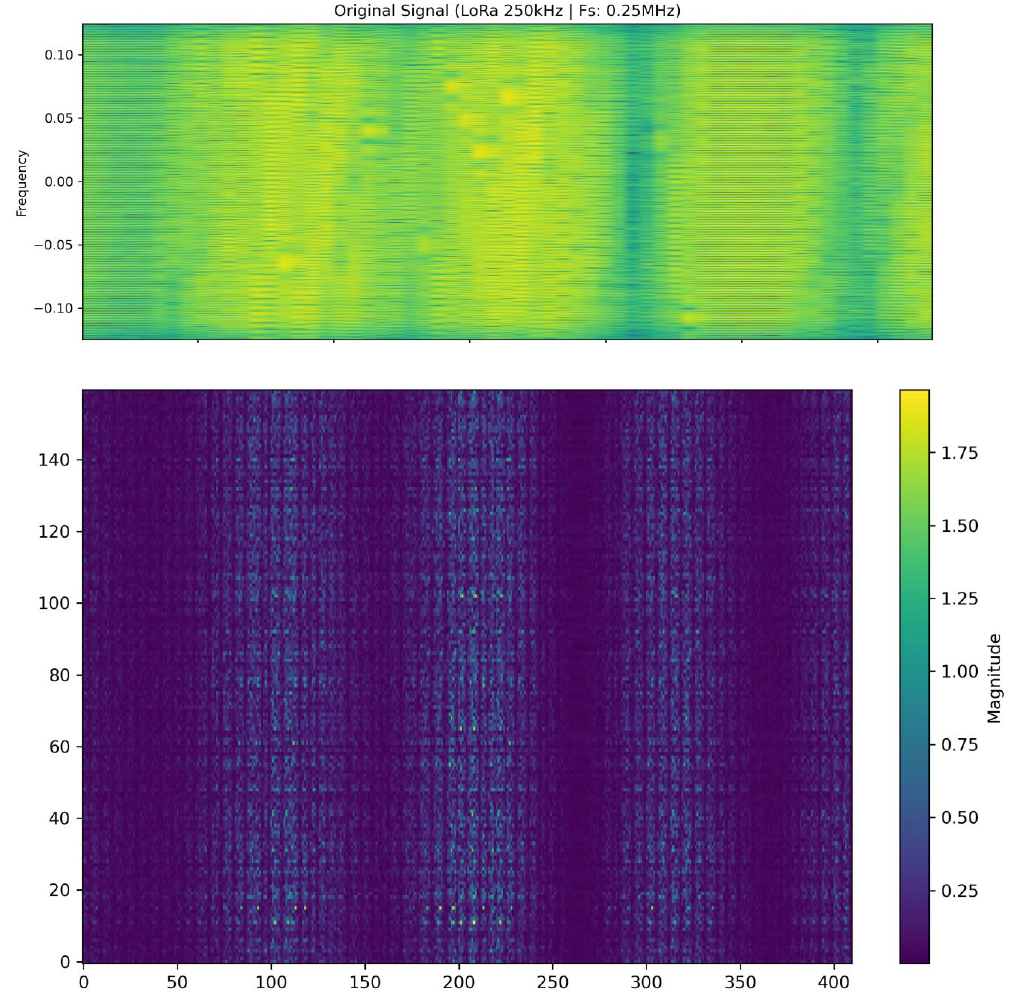}
   \caption{RF token example 2. Top: STFT magnitude of the raw complex-valued I/Q input. Bottom: magnitude heatmap of the tokenizer output.}
   \label{fig:supp_token_2}
\end{figure}

\begin{figure}[t]
  \centering
   \includegraphics[width=0.95\linewidth]{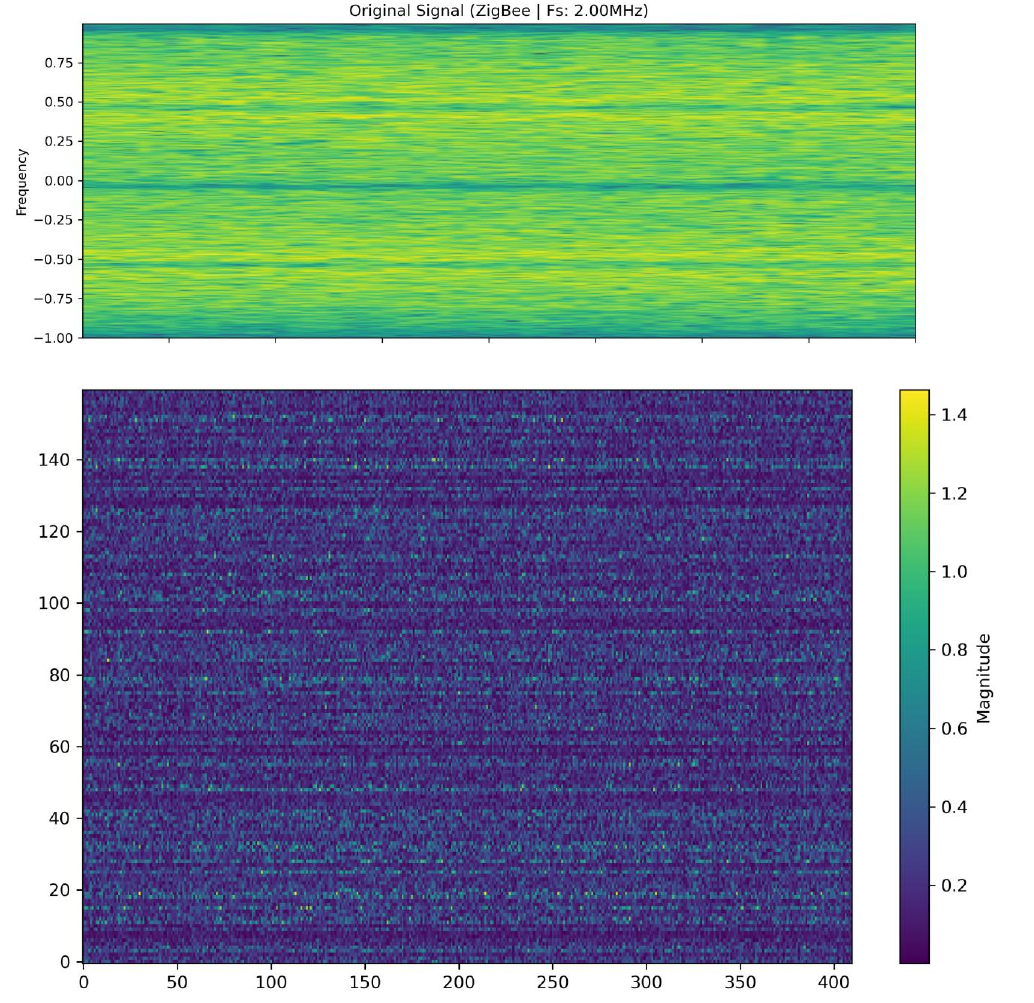}
   \caption{RF token example 3. Top: STFT magnitude of the raw complex-valued I/Q input. Bottom: magnitude heatmap of the tokenizer output.}
   \label{fig:supp_token_3}
\end{figure}

\begin{figure}[t]
  \centering
   \includegraphics[width=0.95\linewidth]{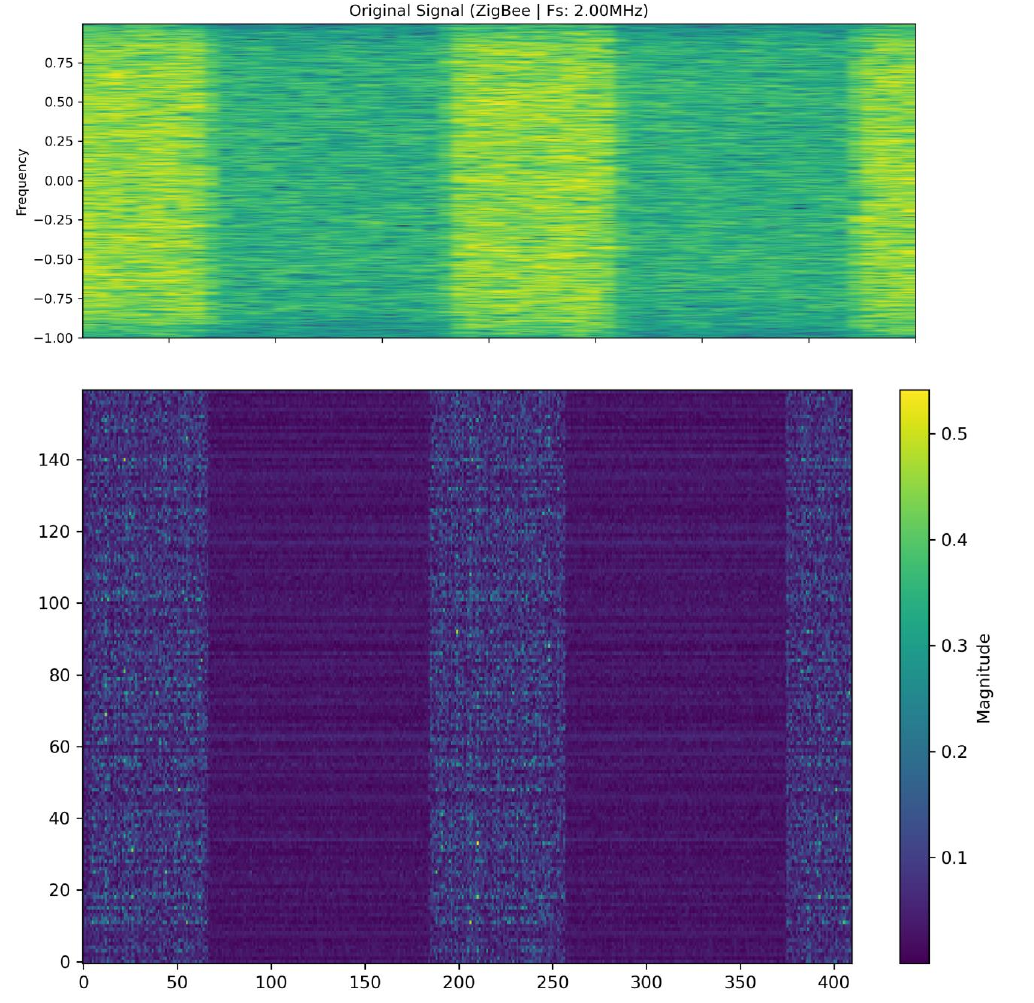}
   \caption{RF token example 4. Top: STFT magnitude of the raw complex-valued I/Q input. Bottom: magnitude heatmap of the tokenizer output.}
   \label{fig:supp_token_4}
\end{figure}

\end{document}